\documentclass[aps,pra,onecolumn,nofootinbib,superscriptaddress,showpacs]{revtex4}
\usepackage{amsmath,amssymb,amsthm}
\usepackage{graphicx}
\usepackage{comment}
\usepackage{color}
\usepackage{soul}
\usepackage{natbib}
\newtheorem{theorem}{Theorem}
\newtheorem{definition}[theorem]{Definition}
\newtheorem{prop}[theorem]{Proposition}
\newtheorem{lemma}[theorem]{Lemma}
\newtheorem{corollary}[theorem]{Corollary}
\newtheorem{example}[theorem]{Example}
\newtheorem{remark}[theorem]{Remark}
\usepackage[title]{appendix}
\usepackage{mathrsfs}

\newcommand{\ip}[2]{\langle #1,#2\rangle}
\newcommand{\Tr}{\operatorname{Tr}}
\newcommand{\norm}[1]{\lVert #1\rVert}
\newcommand{\bra}[1]{\langle #1|}
\newcommand{\ket}[1]{|#1\rangle}
\newcommand{\ketbra}[2]{|#1\rangle\langle #2|}
\newcommand{\HH}{\mathcal H}
\newcommand{\KK}{\mathcal K}
\newcommand{\C}{\mathbb C}

\begin{document}

\title{Entropic Uncertainty Relations from Representations in Bases and Frames}

\author{Jesni Shamsul Shaari}
\affiliation{Department of Physics, Faculty of Science, International Islamic University Malaysia (IIUM),
Jalan Sultan Ahmad Shah, Bandar Indera Mahkota, 25200 Kuantan, Pahang, Malaysia}
\affiliation{IIUM Photonics and Quantum Centre, International Islamic University Malaysia (IIUM),
Jalan Sultan Ahmad Shah, Bandar Indera Mahkota, 25200 Kuantan, Pahang, Malaysia}

\author{Rinie N. M. Nasir}
\affiliation{Center of Mathematical Sciences, Faculty of Computer \& Mathematical Sciences, Universiti Teknologi MARA (UiTM), 40450 Shah Alam, Selangor, Malaysia}

\author{Stefano Mancini}
\affiliation{School of Science \& Technology, University of Camerino, I-62032 Camerino, Italy}
\affiliation{INFN Sezione di Perugia, I-06123 Perugia, Italy}

\date{\today}

\begin{abstract}
Entropic uncertainty relations express the impossibility of localising the image
of a vector, or of an operator, on few elements of two different orthogonal bases
or, more generally, of two Parseval (generalised) frames. We prove such a relation
for pairs of Parseval $g$-frames of a $D$-dimensional Hilbert space, whose fibres
may have any finite dimension, by Riesz--Thorin interpolation. The bound is
controlled by the largest operator norm of the transfer blocks between the two
$g$-frames. It attains its maximal value if and only if the $g$-frames are block
mutually unbiased. For two orthonormal bases of the $D$-dimensional space, this
maximal value is $\log D$; for two Parseval frames consisting of $M$ and $N$
vectors respectively, it is $\log(MN/D)$. The Naimark isometry of a POVM is a
Parseval g-frame whose block weights are the Born probabilities, so the relation
yields the Krishna--Parthasarathy bound for POVMs of arbitrary rank, together with
a tightness criterion. At the operator level, representing the square root of a
state in the tensor-square g-frame extends the relation to mixed states, with a
state-dependent correction that vanishes for pure states.
\end{abstract}



\maketitle

\section{Introduction}

Uncertainty relations are among the most characteristic features of quantum theory. Since the early formulations by Heisenberg and Robertson in terms of variances \cite{Heisenberg1927,Robertson1929}, it has been understood that the statistics of incompatible observables cannot be made simultaneously sharp. Variances, however, depend on the numerical labels attached to measurement outcomes and are state-dependent in a way that can make the bound trivial. This motivated formulations in terms of entropies, which depend only on the outcome probabilities. The entropic approach has its roots in Fourier analysis. Hirschman’s inequality \cite{Hirschman1957} and its sharp form due to Beckner \cite{Beckner1975} led to the Białynicki-Birula–Mycielski relation for position and momentum \cite{Bialynicki1975}. In finite dimensions, the cornerstone is the relation of Maassen and Uffink \cite{Maassen1988}. It bounds the sum of the Shannon entropies of two orthonormal-basis measurements by $-\log c$, where $c$ is the largest overlap between elements of the two bases, and it is proved by Riesz–Thorin interpolation \cite{ReedSimon2}. A comprehensive account of this line of work, including relations with quantum memory, is given in \cite{Coles2017}.

The bound of Maassen and Uffink is largest when the overlaps are all equal, that is, when the two bases are mutually unbiased \cite{Schwinger,Durt}. Mutually unbiased bases (MUBs) are therefore the paradigm of “maximally incompatible” measurements. The idea has been extended beyond vectors. At the level of operators, mutually unbiased unitary operator bases (MUUBs) \cite{Scott2008, ijqi2020}, play the corresponding role for unitary operators. On the other side, frames, which are redundant but still resolve the identity, naturally lead to rank-one POVMs, 
and notions of unbiasedness for frames have been considered \cite{MUF2022}. In each case the uncertainty relation expresses the same fact. An object, whether a vector or an operator, cannot be localised on few elements of two different representations.

This suggests an underlying mathematical structure, which is the one we develop
here. Let $\mathcal{H}$ be a Hilbert space of finite dimension $D$. Orthogonal
bases ($D$ vectors) and Parseval frames ($M\ge D$ vectors) of $\mathcal{H}$
are both instances of one mathematical structure, the Parseval generalised frame
($g$-frame)~\cite{Sun,framebook}. This is a family of $M$ linear maps from
$\mathcal{H}$ into fibres $E_1,\dots,E_M$, of dimensions $e_1,\dots,e_M$, that
jointly form an isometry. The fibres may have dimension greater than one, which
includes fusion frames~\cite{CK} as a special case; when all fibres are
one-dimensional we recover ordinary frames.
In this setting, an uncertainty relation is a statement about the impossibility of
concentrating the image of a vector on few blocks of two $g$-frames, with $M$ and
$N$ blocks respectively. The relevant quantity is the largest operator norm of the
transfer blocks between them. This viewpoint is particularly well suited to POVMs.
The Naimark isometry of a POVM is a Parseval $g$-frame whose block weights are
exactly the Born probabilities, so the measurement entropy is the block entropy,
with no fine-graining of higher-rank elements. As a result we recover directly
the relation of Krishna and Parthasarathy for POVMs of arbitrary
rank~\cite{KP2002} (see also~\cite{hall} for rank-one POVMs), and we obtain a
criterion for when it is tight.

The paper makes the following contributions.

\begin{itemize}

  \item We prove the relation for pairs of orthogonal, not necessarily normalised,
bases of a $D$-dimensional Hilbert space and extend the notion of mutual
unbiasedness accordingly (Theorem~\ref{thm:basis} and Corollary~\ref{cor:mub}). We also
treat unitary operator bases, using the fidelity of~\cite{Acin}, and dyadic
bases, which are tensor squares of vector bases and provide the natural setting
for operators and mixed states.

\item We prove an entropic relation for pairs of Parseval $g$-frames by
Riesz--Thorin interpolation (Theorem~\ref{thm:gframe}). Here the two $g$-frames of the
$D$-dimensional space $\mathcal{H}$ have $M$ and $N$ blocks, with fibre
dimensions $e_i$ and $e'_j$. The maximal value of the bound is
$\log\bigl(\sum_{i,j}\min(e_i,e'_j)/D\bigr)$, attained if and only if the
$g$-frames are block mutually unbiased (Theorem~\ref{thm:gmax}). It reduces to
$\log D$ for two orthonormal bases ($M=N=D$), and to $\log(MN/D)$ for two Parseval
frames with $M$ and $N$ vectors.
  
  \item We obtain the Krishna--Parthasarathy bound for POVMs of arbitrary rank
\cite{KP2002}, together with a tightness criterion (Theorem~\ref{thm:POVM} and
Corollary~\ref{cor:POVMmax}). Here the two POVMs have $M$ and $N$ outcomes, and the
rank $r_i$ (resp.\ $s_k$) of the $i$-th (resp.\ $k$-th) element is the fibre
dimension of the corresponding Naimark $g$-frame.
  
  \item Representing the amplitude operator $\sqrt{\sigma}$ in the tensor-square g-frame extends the relation to mixed states (Theorem~\ref{thm:mixed}).
  The bound acquires a state-dependent correction, interpreted as a correlation between the system and its purification, which vanishes for pure states.
\end{itemize}

The outline of the paper is as follows.
Section~\ref{sec:bases} treats orthogonal bases and presents the interpolation lemma that underlies all later results, illustrating the discussion with unitary operator bases and dyadic bases.
Section~\ref{sec:gframes} introduces Parseval $g$-frames, proves the main relation and characterises its tightness.
Section~\ref{sec:povm} applies it to POVMs, first of rank one and then of arbitrary rank through the Naimark g-frame, and extends it to mixed states.
Section~\ref{sec:conclu} summarises the results and lists open questions.


\section{Orthogonal Bases}\label{sec:bases}

We begin by considering a $D$-dimensional Hilbert space $\HH$. Let $F=\{f_i\}_{i=1}^D$ and $G=\{g_m\}_{m=1}^D$ be two orthogonal bases of $\KK$,
\begin{equation}
\ip{f_i}{f_j}=\kappa_i\delta_{ij},\qquad \ip{g_m}{g_n}=\lambda_m\delta_{mn},\qquad \kappa_i,\lambda_m>0. \label{eq:orth}
\end{equation}
A vector $x\in\HH$ is written $x=\sum_i\alpha_i f_i=\sum_m\beta_m g_m$, with $\ip{f_i}{x}=\kappa_i\alpha_i$ and $\ip{g_m}{x}=\lambda_m\beta_m$. We define the normalised amplitudes
\begin{equation}
p_i=\frac{\sqrt{\kappa_i}\,\alpha_i}{\sqrt{\ip{x}{x}}},\qquad q_m=\frac{\sqrt{\lambda_m}\,\beta_m}{\sqrt{\ip{x}{x}}}, \label{eq:pq}
\end{equation}
so that $\sum_i|p_i|^2=\sum_m|q_m|^2=1$. They are related by a unitary $U$,
\begin{equation}
q_m=\sum_i U_{mi}p_i,\qquad U_{mi}=\frac{\ip{g_m}{f_i}}{\sqrt{\lambda_m\kappa_i}}. \label{eq:U}
\end{equation}
The Shannon entropies are $H_F=-\sum_i|p_i|^2\log|p_i|^2$ and $H_G=-\sum_m|q_m|^2\log|q_m|^2$.

All relations in this paper are obtained from the same two steps: an interpolation inequality between $\ell^p$ norms of the coefficient vectors, and the following passage from norm inequalities to entropies.

\begin{lemma}[]\label{lem:renyi}
Let $a\in\mathbb R_{\ge0}^l$, $b\in\mathbb R_{\ge0}^n$ with $\sum_ia_i^2=\sum_mb_m^2=1$, and let $c>0$ be such that
\begin{equation}
\norm b_s\le c^{\frac{2-t}{t}}\norm a_t\quad\text{for all }1\le t\le2,\ \tfrac1t+\tfrac1s=1. \label{eq:RTgen}
\end{equation}
Then $H(a^2)+H(b^2)\ge-2\log c$, where $H(a^2)=-\sum_ia_i^2\log a_i^2$.
\end{lemma}
\begin{proof}
Set $t=2\tau$, $s=2\zeta$ with $\tau\in(\tfrac12,1)$, so $1/\tau+1/\zeta=2$ and $\zeta>1$. Taking twice the logarithm of Eq.~\eqref{eq:RTgen} and multiplying by $\tau/(1-\tau)>0$,
\begin{equation}
\frac{\tau}{\zeta(1-\tau)}\log\sum_mb_m^{2\zeta}\le2\log c+\frac1{1-\tau}\log\sum_ia_i^{2\tau}.
\end{equation}
From $1/\tau+1/\zeta=2$ one finds $\tau/\zeta=2\tau-1$ and $1-\zeta=(\tau-1)/(2\tau-1)$, hence $\tau/[\zeta(1-\tau)]=-1/(1-\zeta)$. With the R\'enyi entropy $H_\theta(a^2)=\frac1{1-\theta}\log\sum_ia_i^{2\theta}$ the inequality reads $H_\zeta(b^2)+H_\tau(a^2)\ge-2\log c$. Letting $\tau\to1^-$ (so $\zeta\to1^+$) gives the claim.
\end{proof}

\begin{theorem}\label{thm:basis}
For any $x\in\HH$ represented in $F$ and $G$,
\begin{equation}
H_F+H_G\ \ge\ -2\log\max_{m,i}\frac{|\ip{g_m}{f_i}|}{\sqrt{\lambda_m\kappa_i}}. \label{eq:thm1}
\end{equation}
\end{theorem}
\begin{proof}
We follow the interpolation strategy of Maassen and Uffink \cite{Maassen1988}. Let $c=\max_{m,i}|U_{mi}|$. Then $|(Up)_m|\le c\sum_i|p_i|$, hence $\norm U_{1\to\infty}\le c$, while unitarity gives $\norm U_{2\to2}=1$. The Riesz--Thorin theorem \cite{ReedSimon2} yields $\norm{Up}_s\le c^{\frac{2-t}{t}}\norm p_t$ for $1\le t\le2$, $1/t+1/s=1$. Apply Lemma~\ref{lem:renyi} with $a_i=|p_i|$, $b_m=|q_m|$.
\end{proof}

The theorem expresses a trade-off in how sharply $x$ can be represented in $F$ and $G$. To see how large the bound can be, we state the following.

\begin{corollary}\label{cor:max}
The lower bound in Eq.~\eqref{eq:thm1} attains its maximal value $\log D$ if and only if the normalised overlaps $|\ip{g_m}{f_i}|/\sqrt{\lambda_m\kappa_i}$ are constant for all $i,m$.
\end{corollary}
\begin{proof}
Unitarity gives $1=\sum_i|U_{mi}|^2\le D\max_{m,i}|U_{mi}|^2$, so $1/\max|U_{mi}|\le\sqrt D$ and the bound is at most $\log D$. Equality requires $|U_{mi}|^2\le1/D$ for all $i,m$; since each row sums to $1$ over $D$ entries, every entry equals $1/D$. Conversely, if $|U_{mi}|=K$ for all $i,m$ then $DK^2=1$.
\end{proof}

The constant-overlap condition is reminiscent of mutually unbiased bases (MUBs) \cite{Schwinger,Durt}. MUBs satisfy it, but the converse need not hold, and the standard definition of MUBs applies to orthonormal bases only. We therefore generalise.

\begin{definition}\label{def:mub}
Two orthogonal bases $F,G$ as above are mutually unbiased if there is a constant $K>0$ with $|\ip{g_m}{f_i}|=K$ for all $i,m$.
\end{definition}

\begin{corollary}\label{cor:mub}
If $F$ and $G$ are mutually unbiased, the bound in Eq.~\eqref{eq:thm1} equals $\log D$.
\end{corollary}
\begin{proof}
Here $|U_{mi}|=K/\sqrt{\lambda_m\kappa_i}$. Row-normalisation gives $\frac{K^2}{\lambda_m}\sum_i\frac1{\kappa_i}=1$, hence $\lambda_m=K^2\sum_i\kappa_i^{-1}$ for all $m$, i.e.\ $\lambda_m=\lambda$. The same argument on columns gives $\kappa_i=\kappa$. The normalised overlap is the constant $K/\sqrt{\lambda\kappa}$ and Corollary~\ref{cor:max} applies.
\end{proof}


\subsection{Unitary operator bases}\label{sec:unitary}
As an example of the preceding result, we consider orthogonal bases of unitary operators.
Let $\mathcal{B}(\HH)$ carry the Hilbert--Schmidt inner product $\ip{U}{V}_{HS}=\Tr(U^\dagger V)$. Following Ac\'{\i}n \emph{et al.}\ \cite{Acin}, the fidelity between unitaries is
\begin{equation}
\Big|\int d\phi\,\bra\phi V^\dagger U\ket\phi\Big|^2=\frac1{D^2}\big|\Tr[V^\dagger U]\big|^2 , \label{eq:fid}
\end{equation}
with $d\phi$ the normalised uniform measure on pure states. Consider two unitary operator bases $\{U_i\}_{i=1}^{D^2}$, 
$\{V_m\}_{m=1}^{D^2}$ with $\Tr[U_i^\dagger U_j]=D\,\delta_{ij}$, $\Tr[V_m^\dagger V_n]=D\,\delta_{mn}$, and a unitary $W=\sum_i\alpha_iU_i=\sum_m\beta_mV_m$. Then $|\alpha_i|^2=\frac1{D^2}|\Tr[U_i^\dagger W]|^2$ and $|\beta_m|^2=\frac1{D^2}|\Tr[V_m^\dagger W]|^2$ are fidelities. Here $\kappa_i=\lambda_m=D$ and $\ip{W}{W}_{HS}=D$, so the amplitudes of Eq.~\eqref{eq:pq} reduce to $p_i=\alpha_i$, $q_m=\beta_m$, and
\begin{equation}
H_U+H_V\ge-2\log\max_{i,m}\frac{|\Tr[V_m^\dagger U_i]|}{D}. \label{eq:uub}
\end{equation}
Since $\dim \mathcal{B}(\HH)=D^2$, the maximal bound is $\log D^2$, attained when $|\Tr[V_m^\dagger U_i]|=1$ for all $i,m$, i.e.\ for mutually unbiased unitary operator bases (MUUBs) \cite{ijqi2020}; a complete set of MUUBs forms an equally weighted unitary $2$-design \cite{Scott2008}. Unitary operator bases are not tensor products of vector bases, so this operator-level statement is not reducible to a relation on vectors of $\HH$.


\subsection{Dyadic bases}\label{sec:dyadic}
As another example, we consider orthogonal bases of $\mathcal B(\mathcal H)$ constructed from dyads of vectors. Specifically, let $Z=\{\ketbra ij\}_{i,j=0}^{D-1}$ and $X=\{\ketbra{e_m}{e_n}\}_{m,n=0}^{D-1}$, where $\{\ket i\}$, $\{\ket{e_m}\}$ are orthonormal bases of $\HH$. 
Hence, any operator (unitary, observable, or state) can be written as,
\begin{equation}
A=\sum_{i,j}a_{ij}\ketbra ij=\sum_{m,n}b_{mn}\ketbra{e_m}{e_n}, \label{eq:dy}
\end{equation}
with $\sum|a_{ij}|^2/\Tr[A^\dagger A]=\sum|b_{mn}|^2/\Tr[A^\dagger A]=1$. With $H_Z=-\sum|a_{ij}|^2\log|a_{ij}|^2$ (normalised) and similarly $H_X$, Theorem~\ref{thm:basis} gives
\begin{equation}
H_Z+H_X\ge-2\log C,\qquad C=\max_{i,m}|\ip{i}{e_m}|^2. \label{eq:ZX}
\end{equation}
No operator can be sharply represented in both $Z$ and $X$.

\begin{corollary}\label{cor:MU}
For a pure state $A=\ketbra\psi\psi$, Eq.~\eqref{eq:ZX} reduces to the Maassen--Uffink relation \cite{Maassen1988}.
\end{corollary}
\begin{proof}
Write $\ket\psi=\sum_ia_i\ket i=\sum_mb_m\ket{e_m}$. Then $A=\sum a_ia_j^*\ketbra ij=\sum b_mb_n^*\ketbra{e_m}{e_n}$ and $\Tr A^\dagger A=1$. The coefficients are $a_ia_j^*$, so $H_Z=-\sum_{i,j}|a_i|^2|a_j|^2\big(\log|a_i|^2+\log|a_j|^2\big)=-2\sum_i|a_i|^2\log|a_i|^2$, and likewise $H_X=-2\sum_m|b_m|^2\log|b_m|^2$. Eq.~\eqref{eq:ZX} becomes $H(Z|\psi)+H(X|\psi)\ge-\log\max_{i,m}|\ip i{e_m}|^2$, with $|a_i|^2=\bra\psi i\rangle\langle i\ket\psi$ and $|b_m|^2=\bra\psi e_m\rangle\langle e_m\ket\psi$ the Born probabilities.
\end{proof}

For pure states this adds nothing beyond specialising Theorem~\ref{thm:basis} to kets, as in \cite{Maassen1988}: the dyadic frame is the tensor square of the vector bases, which is why the entropies double. Its use is at the level of operators, and of mixed states, where the amplitude operator $\sqrt\sigma$ is represented (see Sec.~\ref{sec:mixed} below).


\section{Parseval $g$-frames}\label{sec:gframes}
\subsection{Definition and uncertainty relation}
Let $\HH$ be a $D$-dimensional Hilbert space, and $E=\{E_i\}_{i=1}^M$ be a family of finite-dimensional Hilbert spaces, with $e_i=\dim E_i$. A family of linear maps $\Phi_i:\HH\to E_i$ is a \emph{Parseval g-frame} (generalised frame \cite{Sun}; for frames in general see \cite{framebook}) if
\begin{equation}
\sum_i\norm{\Phi_ix}^2=\norm x^2\quad\forall x\in\HH,\qquad\text{equivalently}\quad\sum_i\Phi_i^\dagger\Phi_i=I_\HH, \label{eq:gP}
\end{equation}
i.e.\ $\Phi=(\Phi_i):\HH\to\bigoplus_iE_i$ is an isometry. Then $x=\sum_i\Phi_i^\dagger\Phi_ix$, so $\Phi_ix\in E_i$ is the coefficient of the component of $x$ along block $i$. The following are special cases: if every $E_i=\C$ and $\Phi_ix=\ip{\hat f_i}{x}$ one has an ordinary Parseval frame $\{\hat f_i\}$ (an orthonormal basis if $M=D$); if $\Phi_i^\dagger\Phi_i$ are mutually orthogonal projections one has the weights of an orthogonal decomposition of $\HH$ (a Parseval fusion frame \cite{CK} in the projective case). In general the coefficients $\Phi_ix$ are vectors in $E_i$ and only their norms enter the entropy; the relation below is therefore a statement about localising the image $\Phi x$ on few blocks, not about expansion coefficients along fixed vectors.

For $x\ne0$ define the block weights and block entropy
\begin{equation}
P_i=\frac{\norm{\Phi_ix}^2}{\norm x^2},\qquad H_\Phi(x)=-\sum_iP_i\log P_i,
\end{equation}
and the same for a second Parseval g-frame $\Phi'_j:\HH\to E'_j$, $j=1,\dots,N$. The \emph{transfer blocks} are $T_{ji}=\Phi'_j\Phi_i^\dagger:E_i\to E'_j$.

\begin{theorem}\label{thm:gframe}
For any nonzero $x\in\HH$ and Parseval $g$-frames $\Phi,\Phi'$,
\begin{equation}
H_\Phi(x)+H_{\Phi'}(x)\ \ge\ -2\log\max_{i,j}\norm{T_{ji}}_{op}. \label{eq:gthm}
\end{equation}
\end{theorem}
\begin{proof}
Let $\alpha_i=\Phi_ix$, $\beta_j=\Phi'_jx$. Since $x=\sum_i\Phi_i^\dagger\alpha_i$, $\beta_j=\sum_iT_{ji}\alpha_i$, i.e.\ $\beta=T\alpha$. We denote by $\ell^p(E)$, the normed space of tuples
$\alpha=(\alpha_i)_{i=1}^{M}$, where $\alpha_i\in E_i$,
equipped with the norm
$\norm\alpha_{p}=(\sum_i\norm{\alpha_i}^p)^{1/p},1\leq p<\infty$
and $\|\alpha\|_\infty=\max_{1\leq i\leq M}\|\alpha_i\|$. We define $\ell^p( E')$ analogously, for tuples
$\beta=(\beta_j)_{j=1}^{N}$, where $\beta_j\in E'_j$. 

Let us consider the endpoint $(1,\infty)$. With $\gamma_*=\max_{i,j}\norm{T_{ji}}_{op}$, $\norm{\beta_j}\le\sum_i\norm{T_{ji}}_{op}\norm{\alpha_i}\le\gamma_*\norm\alpha_1$, so $\norm T_{\ell^1(E)\to\ell^\infty(E')}\le\gamma_*$.

We next consider the endpoint $(2,2)$. $T=\Phi'\Phi^\dagger$ with $\norm{\Phi'}=1$ and $\norm{\Phi^\dagger}=1$, so $\norm T_{\ell^2(E)\to\ell^2(E')}\le1$.

Now, the fibre families $(E_i)$, $(E'_j)$ are the same at both endpoints, so the vector-valued $\ell^p$ spaces form complex interpolation scales, $[\ell^{p_0}(E),\ell^{p_1}(E)]_\theta=\ell^{p_\theta}(E)$ isometrically \cite{BP,BL}, and the Riesz--Thorin theorem gives $\norm\beta_s\le\gamma_*^{\frac{2-t}t}\norm\alpha_t$ for $1\le t\le2$, $1/t+1/s=1$. Normalise by $\norm x$: $a_i=\norm{\alpha_i}/\norm x=\sqrt{P_i}$, $b_j=\sqrt{P'_j}$ satisfy the hypothesis of Lemma~\ref{lem:renyi} with $c=\gamma_*$, which gives Eq.~\eqref{eq:gthm}.
\end{proof}

\begin{corollary}[]\label{cor:frames}
For Parseval frames $\hat F=\{\hat f_i\}_{i=1}^M$, $\hat G=\{\hat g_j\}_{j=1}^N$ of $\HH$ and nonzero $x$, with $H_{\hat F}=-\sum_i|p_i|^2\log|p_i|^2$, $p_i=\ip{\hat f_i}{x}/\norm x$, and similarly $H_{\hat G}$,
\begin{equation}
H_{\hat F}+H_{\hat G}\ge-2\log\max_{i,j}|\ip{\hat g_j}{\hat f_i}|. \label{eq:thm6}
\end{equation}
\end{corollary}
\begin{proof}
Take $E_i=E'_j=\C$, $\Phi_ix=\ip{\hat f_i}{x}$; then $T_{ji}=\ip{\hat g_j}{\hat f_i}$.
\end{proof}
For $M=N=D$ the frames are orthonormal bases and Theorem~\ref{thm:basis} is recovered.


\subsection{Mutual unbiasedness and tightness}\label{sec:tight}
\begin{prop}[]\label{prop:sum}
The following sum rule holds true: $\sum_{i,j}\norm{T_{ji}}_{HS}^2=D$.
\end{prop}
\begin{proof}
It is $\sum_i\norm{\Phi'_j\Phi_i^\dagger}_{HS}^2=\Tr[\Phi'_j(\sum_i\Phi_i^\dagger\Phi_i)\Phi_j'^\dagger]=\Tr[\Phi'_j\Phi_j'^\dagger]$, and $\sum_j\Tr[\Phi_j'^\dagger\Phi'_j]=\Tr I_\HH=D$.
\end{proof}

\begin{definition}\label{def:bmu}
Two Parseval $g$-frames are block mutually unbiased if there is $\gamma>0$ such that, for all $i,j$, every nonzero singular value of $T_{ji}$ equals $\gamma$ and $\operatorname{rank}T_{ji}=\min(e_i,e'_j)$.
\end{definition}

\begin{theorem}\label{thm:gmax}
The lower bound in Eq.~\eqref{eq:gthm} is at most $\log\big[\sum_{i,j}\min(e_i,e'_j)/D\big]$, with equality if and only if $\Phi$ and $\Phi'$ are block mutually unbiased; then $\gamma^2=D/\sum_{i,j}\min(e_i,e'_j)$.
\end{theorem}
\begin{proof}
With $\gamma_*=\max\norm{T_{ji}}_{op}$ and Proposition~\ref{prop:sum},
\begin{equation}
D=\sum\norm{T_{ji}}_{HS}^2\le\sum\operatorname{rank}(T_{ji})\norm{T_{ji}}_{op}^2\le\sum\min(e_i,e'_j)\norm{T_{ji}}^2_{op}\le\gamma_*^2\sum\min(e_i,e'_j),
\end{equation}
so $-2\log\gamma_*\le\log[\sum\min(e_i,e'_j)/D]$. Equality holds iff all three steps are tight: flat nonzero spectrum, full rank $\min(e_i,e'_j)$, and $\norm{T_{ji}}_{op}=\gamma_*$ for every $(i,j)$. Conversely, under Definition~\ref{def:bmu}, $\norm{T_{ji}}_{HS}^2=\min(e_i,e'_j)\gamma^2$, and summing gives $D=\gamma^2\sum\min(e_i,e'_j)$.
\end{proof}

For scalar fibres $\min(e_i,e'_j)=1$ and the bound is $\log(MN/D)$. Block mutual unbiasedness then reduces to $|\ip{\hat g_j}{\hat f_i}|=K>0$ for all $i,j$, which we call \emph{mutually unbiased Parseval frames}; this differs from \cite{MUF2022} in that frame elements are not required to be individually normalised. We thus have:

\begin{corollary}\label{cor:muf}
For Parseval frames, the maximal lower bound in Eq.~\eqref{eq:thm6} is $\log(MN/D)$, attained if and only if $\hat F$ and $\hat G$ are mutually unbiased. For $M=N=D$ it is $\log D$, attained for MUBs.
\end{corollary}


\section{POVMs}\label{sec:povm}
We now apply the preceding uncertainty relations for Parseval frames and \(g\)-frames to quantum measurements described by POVMs. We first consider rank-one POVMs, which are naturally associated with Parseval frames, and then extend the treatment to arbitrary-rank POVMs through the Naimark representation. Finally, we consider the extension to mixed states.
\subsection{Rank-one POVMs}
Let $\mathcal M=\{\ketbra{m_i}{m_i}\}_{i=1}^M$ be a rank-one POVM, $\sum_i\ketbra{m_i}{m_i}=I_\HH$. This says precisely that $\{\ket{m_i}\}$ is a Parseval frame of $\HH$, with $\ip{m_i}{\psi}$ the coefficients of a state $\ket\psi$ and $|\ip{m_i}{\psi}|^2$ the Born probabilities. Applying corollary~\ref{cor:frames} to the Parseval frames
$\{|m_i\rangle\}_{i=1}^{M}$ and
$\{|n_k\rangle\}_{k=1}^{N}$ gives directly
\begin{equation}
H(\mathcal M|\psi)+H(\mathcal N|\psi)\ge-\log\max_{i,k}|\ip{n_k}{m_i}|^2, \label{eq:rank1}
\end{equation}
which is the relation of Krishna and Parthasarathy (KP) \cite{KP2002} for rank-one POVMs (a similar relation was obtained by Hall \cite{hall}), since $\norm{\sqrt{\ketbra{n_k}{n_k}}\sqrt{\ketbra{m_i}{m_i}}}^2=|\ip{n_k}{m_i}|^2$. Moreover, by Corollary~\ref{cor:muf} the bound cannot exceed $\log(MN/D)$ for $m,n$ outcomes, with equality iff $|\ip{n_k}{m_i}|$ is constant.


\subsection{POVMs of arbitrary rank: the Naimark g-frame}\label{sec:naimark}
Let $\mathcal M=\{M_i\}_{i=1}^M$ and $\mathcal N=\{N_k\}_{k=1}^N$ be POVMs on $\HH$, $\sum_iM_i=\sum_kN_k=I$, with ranks $r_i$ and $s_k$. Factorise the POVMs elements as follow
\begin{equation}
M_i=A_iA_i^\dagger,\quad N_k=B_kB_k^\dagger,\qquad A_i:\C^{r_i}\to\HH,\ B_k:\C^{s_k}\to\HH,
\end{equation}
for instance $A_i=\sum_a\ket{m_{ia}}\bra a$ with $M_i=\sum_a\ketbra{m_{ia}}{m_{ia}}$ the spectral decomposition (eigenvalues absorbed); two factorisations differ by a unitary on $\C^{r_i}$. Define
\begin{equation}
\Phi_i=A_i^\dagger:\HH\to\C^{r_i},\qquad \Phi'_k=B_k^\dagger:\HH\to\C^{s_k}.
\end{equation}
Then $\sum_i\Phi_i^\dagger\Phi_i=\sum_iM_i=I$, so $\Phi$ is a Parseval g-frame of $\HH$: it is the Naimark isometry $\HH\to\bigoplus_i\C^{r_i}$ of the POVM. The block weights of a pure state are the Born probabilities,
\begin{equation}
\norm{\Phi_i\psi}^2=\bra\psi M_i\ket\psi=p_i,\qquad H_\Phi(\psi)=H(\mathcal M|\psi),
\end{equation}
so the block entropy is exactly the measurement entropy, with no fine-graining. The transfer blocks are $G_{ki}=B_k^\dagger A_i\in\C^{s_k\times r_i}$ (the blocks of $V_{\mathcal N}V_{\mathcal M}^\dagger$ for the two Naimark isometries), and by the $C^*$-identity
\begin{equation}
\norm{G_{ki}}_{op}^2=\norm{B_k^\dagger A_iA_i^\dagger B_k}=\norm{M_i^{1/2}N_kM_i^{1/2}}=\norm{\sqrt{N_k}\sqrt{M_i}}^2, \label{eq:Gnorm}
\end{equation}
which depends on the POVM elements only.

\begin{theorem}\label{thm:POVM}
For any POVMs $\mathcal M,\mathcal N$ on $\HH$ and any pure state $\ket\psi$,
\begin{equation}
H(\mathcal M|\psi)+H(\mathcal N|\psi)\ \ge\ -\log\max_{i,k}\norm{\sqrt{N_k}\sqrt{M_i}}^2 . \label{eq:KPgen}
\end{equation}
\end{theorem}
\begin{proof}
Theorem~\ref{thm:gframe} with $\Phi,\Phi'$ of Sec.\ref{sec:gframes} give  : $H(\mathcal M|\psi)+H(\mathcal N|\psi)\ge-2\log\max\norm{G_{ki}}_{op}$. Finally using and Eq.~\eqref{eq:Gnorm} we arrive at the desired result.
\end{proof}

This is the KP relation for arbitrary POVMs, and it contains Eq.~\eqref{eq:rank1} for $r_i=s_k=1$. By Theorem~\ref{thm:gmax}, with $e_i=r_i$, $e'_k=s_k$, we have:

\begin{corollary}\label{cor:POVMmax}
The lower bound in Eq.~\eqref{eq:KPgen} is at most $\log\big[\sum_{i,k}\min(r_i,s_k)/D\big]$, with equality if and only if $\mathcal M$ and $\mathcal N$ are block mutually unbiased, i.e.\ there is $\gamma>0$ such that every $G_{ki}=B_k^\dagger A_i$ has all nonzero singular values equal to $\gamma$ and rank $\min(r_i,s_k)$ (equivalently $A_i^\dagger N_kA_i$ is $\gamma^2$ times a projector of rank $\min(r_i,s_k)$). Then $\gamma^2=D/\sum_{i,k}\min(r_i,s_k)$.
\end{corollary}
The sum rule here reads $\sum_{i,k}\norm{G_{ki}}_{HS}^2=\sum_k\Tr N_k=D$. The condition concerns the constant only and is state-independent.

\begin{example}
Let $D$ be even, $\mathcal M=\{P,I-P\}$ with $\operatorname{rank}P=D/2$, and $\mathcal N=\{\ketbra{n_k}{n_k}\}_{k=1}^D$ an orthonormal basis with $\bra{n_k}P\ket{n_k}=1/2$ for all $k$ (for $D=2$: $Z$-projectors against the $X$ basis). Then $\norm{G_{ki}}^2=1/2$, $\sum\min(r_i,s_k)=2D$, and the bound is $\log2$, attained by the criterion of Corollary~\ref{cor:POVMmax}.
\end{example}

\begin{remark}
(i) The blocks $\Phi_i^\dagger\Phi_i=M_i$ are orthogonal projections only if $\mathcal M$ is projective, in which case $\{\operatorname{ran}M_i\}$ is an orthogonal Parseval fusion frame; for a general POVM the structure is a g-frame, not a fusion frame.
(ii) Applying Corollary~\ref{cor:frames} to the fine-grained rank-one refinements bounds the entropies of the fine-grained statistics, $H(\widetilde{\mathcal M}|\psi)=H(\mathcal M|\psi)+\sum_ip_iH(a|i)$, and converting to the physical statistics costs up to $\log r_{\max}+\log s_{\max}$; the block entropy avoids this because it does not resolve the structure inside a block. The first endpoint estimate requires the operator norm of each block; the Hilbert--Schmidt norm would give a strictly weaker constant. 
(iii) The block entropy $H(\mathcal{M}|\psi)$ should also be distinguished from
the observational entropy 
$S_{\mathcal{M}}(\sigma)=-\sum_i p_i\log(p_i/\mathrm{Tr}M_i)
=H(\mathcal{M}|\sigma)+\sum_i p_i\log\mathrm{Tr}M_i$ (see e.g. \cite{RMWS26}),
which is a coarse-grained entropy defined by the same POVM and which
accounts for the dimension $\mathrm{Tr}M_i$ of each block. The two differ
by the weighted block volumes, and coincide up to a constant when all
$\mathrm{Tr}M_i$ are equal. Both are functions of the Born probabilities of the same
Naimark $g$-frame, so a relation for observational entropies can be
formulated within the same setting.
\end{remark}


\subsection{Operator level and mixed states}\label{sec:mixed}
The relations above are for pure states. For a density operator $\sigma$, the representation to use is that of the amplitude operator $\sqrt\sigma\in \mathcal{B}(\HH)$, which has unit Hilbert--Schmidt norm, equals $\sigma$ for pure states, and is the canonical purification of $\sigma$ under $\mathcal{B}(\HH)\cong\HH\otimes\overline\HH$. 

\begin{lemma}\label{lem:blockPOVM}
The maps $\Phi_{ij}:B(\HH)\to\C^{r_i\times r_j}$, $\Phi_{ij}(X)=A_i^\dagger XA_j$, form a Parseval g-frame of $\mathcal{B}(\HH)$ (Hilbert--Schmidt norm, Frobenius norm on blocks), with $\Phi_{ij}^\dagger(V)=A_iVA_j^\dagger$. Under $\mathcal{B}(\HH)\cong\HH\otimes\overline\HH$ it is the tensor square $\Phi_{ij}=\Phi_i\otimes\overline{\Phi_j}$. Its transfer blocks are $T_{(kl),(ij)}(V)=G_{ki}VG_{lj}^\dagger$, with $\norm{T_{(kl),(ij)}}_{op}=\norm{G_{ki}}_{op}\norm{G_{lj}}_{op}$.
\end{lemma}
\begin{proof}
Using $\sum_jA_jA_j^\dagger=I$ twice, $\sum_{i,j}\norm{A_i^\dagger XA_j}_{HS}^2=\sum_i\Tr[A_i^\dagger X(\sum_jA_jA_j^\dagger)X^\dagger A_i]=\Tr[X^\dagger X]$. The transfer block is $B_k^\dagger A_iVA_j^\dagger B_l=G_{ki}VG_{lj}^\dagger$, which acts as $G_{ki}\otimes\overline{G_{lj}}$ on vectorised blocks; the operator norm of a tensor product is the product of the norms.
\end{proof}

For a pure state $\rho=\ketbra\psi\psi$, $\Phi_{ij}(\rho)=v_iv_j^\dagger$ with $v_i=A_i^\dagger\psi$, so the weights are $p_ip_j$, the block entropy is $2H(\mathcal M|\psi)$, and Theorem~\ref{thm:gframe} returns Theorem~\ref{thm:POVM}: at the operator level pure states give nothing new.

For general $\sigma$ set $P_{ij}=\norm{A_i^\dagger\sqrt\sigma A_j}_{HS}^2$ and $P'_{kl}=\norm{B_k^\dagger\sqrt\sigma B_l}_{HS}^2$.

\begin{lemma}\label{lem:marg}
$P$ is a symmetric probability distribution with both marginals equal to the Born distribution, $\sum_jP_{ij}=\sum_jP_{ji}=\Tr[\sigma M_i]=:p_i$; likewise $P'$ with $q_k=\Tr[\sigma N_k]$.
\end{lemma}
\begin{proof}
Normalisation is Lemma~\ref{lem:blockPOVM}. Using $\sum_jA_jA_j^\dagger=I$, $\sum_jP_{ij}=\Tr[A_i^\dagger\sqrt\sigma(\sum_jA_jA_j^\dagger)\sqrt\sigma A_i]=\Tr[\sigma M_i]$. Symmetry follows from $\sqrt\sigma=\sqrt\sigma^\dagger$.
\end{proof}

Let $H(P)=-\sum P_{ij}\log P_{ij}$ and $I(P)=2H(p)-H(P)\ge0$, the mutual information between the two indices of $P$; likewise $I(P')$.

\begin{theorem}\label{thm:mixed}
For any POVMs $\mathcal M,\mathcal N$ and any density operator $\sigma$,
\begin{equation}
H(\mathcal M|\sigma)+H(\mathcal N|\sigma)\ \ge\ -\log\max_{i,k}\norm{\sqrt{N_k}\sqrt{M_i}}^2+\tfrac12\big[I(P)+I(P')\big]\ \ge\ -\log\max_{i,k}\norm{\sqrt{N_k}\sqrt{M_i}}^2 . \label{eq:mixed}
\end{equation}
\end{theorem}
\begin{proof}
Apply Theorem~\ref{thm:gframe} to $X=\sqrt\sigma$ and the $g$-frames of Lemma~\ref{lem:blockPOVM}: $H(P)+H(P')\ge-2\log(\gamma^2)=-4\log\gamma$ with $\gamma=\max\norm{\sqrt{N_k}\sqrt{M_i}}$. By Lemma~\ref{lem:marg}, $H(P)=2H(\mathcal M|\sigma)-I(P)$ and $H(P')=2H(\mathcal N|\sigma)-I(P')$. Substitute and divide by two; the last inequality is $I\ge0$.
\end{proof}
For pure $\sigma$, $P=p\otimes p$, $I=0$, and Theorem~\ref{thm:POVM} is recovered. The constant in Corollary~\ref{cor:POVMmax} is unchanged. The same argument, with $\sqrt\sigma$ in the dyadic bases of Sec.~\ref{sec:dyadic}, extends Corollary~\ref{cor:MU} to the Maassen--Uffink relation for mixed states \cite{Maassen1988}.

\begin{remark}
(i) With $\ket\Psi=\sum_{ab}(\sqrt\sigma)_{ab}\ket a\ket b$ one has $P_{ij}=\Tr[\sqrt\sigma M_i\sqrt\sigma M_j]=\bra\Psi M_i\otimes M_j^T\ket\Psi$: $P$ is the joint outcome distribution of the product POVM $\mathcal M\otimes\mathcal M^T$ on the purification, and $I(P)$ is the mutual information between the outcomes on the system and on its purifying copy. Theorem~\ref{thm:POVM} applied to $\mathcal M\otimes\mathcal M^T$, $\mathcal N\otimes\mathcal N^T$ and $\Psi$ gives $H(P)+H(P')\ge-4\log\gamma$ (since $\norm{\sqrt{N^T}\sqrt{M^T}}=\norm{\sqrt N\sqrt M}$), and subadditivity yields Theorem~\ref{thm:mixed}. So for POVM statistics the operator-level relation is the vector-level relation on the purification; what it contributes is the correction term and its interpretation as a system--purification correlation.
(ii) The bare bound also follows from Theorem~\ref{thm:POVM} by concavity of the entropies in $\sigma$.
(iii) For $\sigma=I/D$ and two mutually unbiased bases, $P=P'=\operatorname{diag}(1/D)$, so $I(P)=I(P')=\log D$ and the right-hand side of Eq.~\eqref{eq:mixed} equals $2\log D$, the actual value of the entropy sum.
(iv) The relations of Refs.\cite{Berta2010,Coles2012} read
\begin{equation}
H(\mathcal{M}|\sigma)+H(\mathcal{N}|\sigma)\;\ge\;
-\log\max_{i,k}\bigl\|\sqrt{N_k}\sqrt{M_i}\bigr\|^{2}+S(\sigma),\label{eq:Berta}
\end{equation}
with the same constant as in Eq.~\eqref{eq:mixed}. Since $I(P)$ is the mutual
information between the outcomes of the local measurements $\mathcal{M}$ and
$\mathcal{M}^{T}$ on $|\Psi\rangle$, and the outcomes on the system prepare on the
purifying copy an ensemble $\{p_i,\rho_{B|i}\}$ with
$\sum_i p_i\rho_{B|i}=\sigma^{T}$, the Holevo bound~\cite{Holevo1973} gives
\begin{equation}
I(P)\le \chi\bigl(\{p_i,\rho_{B|i}\}\bigr)
= S(\sigma)-\sum_i p_i\,S(\rho_{B|i})\le S(\sigma),
\end{equation}
and likewise $I(P')\le S(\sigma)$. Hence
$\tfrac12[I(P)+I(P')]\le S(\sigma)$. Thus, the correction in Eq.~\eqref{eq:mixed} never
exceeds $S(\sigma)$, and the bound of Theorem~\ref{thm:mixed} is in general weaker
than the one in Eq.\eqref{eq:Berta}, with equality in the case of~(iii). What the present
approach contributes is the identification of the correction as a
system--purification correlation, which follows from the same g-frame relation.
\end{remark}


\section{Conclusion}\label{sec:conclu}
Uncertainty relations between the statistics of different physical quantities can be understood as the impossibility of localising the image of a state or operator on few blocks of two different Parseval $g$-frames. Orthogonal bases and Parseval frames arise as special cases corresponding to scalar fibres. This provides a common framework in which uncertainty relations for different types of representations can be studied. 

An important application of this framework concerns quantum measurements. The Naimark isometry of a POVM is a Parseval g-frame of the Hilbert space whose block weights are the Born probabilities, Thus, measurement uncertainty emerges as the vector-level instance of the general relation. In particular, 
the Maassen--Uffink relation for orthonormal bases, and the Krishna--Parthasarathy relation for POVMs of any rank, are recovered directly, without fine-graining. Operator representations enter through tensor-square $g$-frames, which are genuinely needed for operator bases that are not products of vector bases such as unitary operator bases and MUUBs. In the context of POVMs, the operator-level formulation also provides the mixed-state extension, with a state-dependent correction that can be interpreted as a system–purification correlation. 

The maximal lower bounds obtained are $\log D$ for orthogonal bases, $\log(MN/D)$ for Parseval frames, and $\log\big[\sum_{i,j}\min(e_i,e'_j)/D\big]$ for Parseval $g$-frames. These bounds are attained for mutually unbiased bases, mutually unbiased frames and block mutually unbiased $g$-frames, respectively. For Parseval frames and $g$-frames, the corresponding conditions are both necessary and sufficient for attaining the maximal bound, whereas for general orthogonal bases, mutual unbiasedness is only a sufficient condition. We also extend the notion of mutual unbiasedness to non-normalised elements. The framework further encompasses several important examples, including unitary operator bases, dyadic bases constructed from orthonormal bases of pure states, and POVMs.

Taken together, these results support the view that the representation of states and operators in bases, frames and generalised frames lies at the heart of uncertainty relations concerning physical reality. They also suggest several directions for further investigation. 
 These include: establishing whether block mutually unbiased POVM pairs exist for given rank profiles, deriving entropic relations for pairs of general (non-Parseval) $g$-frames, and extending the representation framework to quantum channels.


\end{document}